\documentclass[runningheads]{llncs}
\usepackage[T1]{fontenc}
\usepackage{graphicx}
\usepackage{bbding} 
\usepackage{amsmath}
\usepackage{amsfonts}
\usepackage{algorithm}
\usepackage{algorithmic}
\usepackage{subfig}

\usepackage{hyperref}
\usepackage{color}

\graphicspath{{./figures/}}

\DeclareMathOperator*{\argmax}{arg\,max}

\begin{document}
\title{Neighborhood-Based Collaborative Filtering Bandits}
\author{
    Noah Dani\"els\inst{1}\Envelope\orcidID{0009-0001-7778-4769} \and
    Bart Goethals\inst{1,2}\orcidID{0000-0001-9327-9554}
}
\authorrunning{Noah Dani\"els and Bart Goethals}
\institute{
    University of Antwerp, Antwerp, Belgium\\\email{\{noah.daniels,bart.goethals\}@uantwerpen.be} \and
    Froomle, Antwerp, Belgium
}
\maketitle

{\let\thefootnote\relax\footnotetext{%
This is an Accepted Manuscript version of the following work:
N.~Dani\"els and B.~Goethals, ``Neighborhood-Based Collaborative Filtering Bandits,''
in \emph{Challenges and Algorithms for Knowledge Discovery from Data},
Lecture Notes in Computer Science, Springer, Cham, 2026.
This version of the manuscript has been accepted for publication, after peer review,
but is not the Version of Record and does not reflect post-acceptance improvements
(such as copyediting or typesetting), or any corrections.
The final authenticated version is available online at:
\url{https://doi.org/10.1007/978-3-032-03028-3_9}.
Use of this Accepted Manuscript version is subject to the publisher's Accepted Manuscript terms of use:
\url{https://www.springernature.com/gp/open-research/policies/accepted-manuscript-terms}.}}

\begin{abstract}
    We investigate a novel collaborative filtering bandit algorithm using neighborhood-based aggregation.
    Our method determines pairwise user similarities from past interactions and uses them to personalize the predictions of an adapted (contextual) bandit algorithm.
    Personalization is achieved by reweighting past observations, thereby skewing the aggregated information towards interactions with similar users.
    Only taking into account similar users is not enough however and we explicitly incorporate global information to enable good performance in cold-start situations.
    Experiments on three real-world datasets and across different scenarios show that our algorithm performs competitive against state-of-the-art methods while being conceptually more intuitive.
\end{abstract}

\section{Introduction}
The multi-armed bandit framework has garnered significant attention within the recommender systems research community in its attempts to facilitate personalized user experiences, handling changing choice sets and adapting to evolving user preferences~\cite{mabrecsyssurvey}.
Bandit algorithms offer a principled approach to balancing exploration and exploitation in recommendation tasks, enabling systems to learn from user feedback in real-time.
Importantly, they help address the ``cold-start'' problem, efficiently making recommendations even when data is scarce.

With the success of collaborative filtering~\cite{CFchapter}, many recent works have attempted to apply collaborative filtering techniques to bandit learning in order to improve their efficiency.
For example, early works have proposed exploiting known relations between users (e.g. from a social network) to constrain bandit learning~\cite{gangofbandits,colin}.
Other research efforts have applied online clustering techniques to learn user relations online~\cite{club,cofiba,cab,dynucb,sclub,ClexB}, or have attempted to learn latent user and item features through the use of matrix factorization~\cite{guillou2015collaborative,PTS,hlinucb,factorUCB}.
On the other hand, simple neighborhood approaches~\cite{neighborbandit} have mostly been overlooked, despite their persistent success in collaborative filtering~\cite{recsysbook,recsysprogress,kunn}.

In this work, we present a simple neighborhood-based bandit algorithm which performs surprisingly well in a wide range of recommendation scenarios.

\section{Background}
\subsection{Problem Description}
In the classical multi-armed bandit problem~\cite{rlbook}, a learner is faced with a row of slot machines (arms), each with an unknown reward distribution.
The goal is to maximize the total reward obtained over a series of pulls.
This requires balancing the exploration of arms to learn their reward distributions with the exploitation of arms that seem to provide the highest rewards.

In recommender systems, arms represent items and pulling an arm corresponds to recommending the item to a user, with rewards indicating click feedback.
In the standard  setting, all users are treated equally, which means that the recommendations are not personalized.
To allow for personalization, additional information about the user and/or items can be given as context.
In such a setting, the learner can obtain better performance if it is able to infer the associations between contexts and rewards.

In this work, we consider two distinct contextual \emph{scenarios}.
In the ``\emph{semi-contextual}'' scenario, the only contextual information is the identifier of the current user, which allows for all interactions of the same user to be linked together.
In the broader ``\emph{contextual}'' scenario the learner additionally has access to feature vectors describing the available items.
This allows the learner to generalize to new items as in content-based recommendations.

We consider these scenarios separately because in practice it is often difficult to obtain useful item features, especially in domains where data is scarce and bandit learning is most useful (e.g.
in news or online media).
As the quality and availability of contextual information directly impacts performance, we investigate how various approaches handle these scenarios differently.

\subsection{Notation}
Formally, the problem we consider is described as follows:
In each round $t$ the learner is presented with a user identifier $u_t \in \mathcal{U}$ and a subset of available items $\mathcal{A}_t\subseteq\mathcal{A}$.
In the full contextual scenario, the learner also observes $|\mathcal{A}_t|$ $d$-dimensional context vectors $\mathbf{x}_{t,1},\dots,\mathbf{x}_{t,k_t}\in\mathbb{R}^d$ associated with the available items.
The learner then chooses an item $a_t\in\mathcal{A}_t$ to recommend and observes a reward $r_t\in\{0,1\}$ indicating whether the recommendation was clicked.
The learner incorporates this interaction in it's model and starts the next round.

\subsection{Solutions}
\subsubsection{Non-contextual}
Common solutions for the classic non-contextual multi-armed bandit problem include $\epsilon$-greedy, Upper Confidence Bound (UCB), and Thompson Sampling (TS).
$\epsilon$-Greedy is a simple approach that uses a combination of random exploration and greedy arm selection.
UCB considers the upper confidence bound of am arm's expected reward, which encourages exploration of arms with uncertain rewards while exploiting arms that appear to have higher expected rewards.
Thompson Sampling employs a Bayesian approach by sampling from the posterior distribution of arm rewards, selecting the arm with the highest sampled value.
This results in pulling arms in proportion with the probability that they are optimal given the algorithm's current belief about the arms' distributions.
In this work we focus on UCB-like algorithms, but some of our results are also applicable to TS.

\subsubsection{Semi-contextual}
For the semi-contextual scenario, one approach could be to use a separate instance of UCB per user.
This allows for personalization, but it also severely limits the available information as the recommendation can depend only on previous interactions with the current user.

For this reason, various works have tried to leverage collaborative effects to improve the sample efficiency of this personalized approach.
For example, if two users are expected to behave similarly, the interactions of either can be used to inform decisions for the other.
This principle allows the separate instances of UCB to share feedback and learn faster.
To this end, some works have focused on exploiting users relationships known a priori to the learner~\cite{gangofbandits,colin} while other studies have focused on clustering techniques to learn the user relationships from the interactions in an online manner~\cite{club,cab,cofiba,dynucb,sclub}.
Our work falls into the second research direction but differs in that we do not use clustering but a very simple similarity-based weighting approach.

\subsubsection{Contextual} \label{sec:related_lim}
For the contextual scenario, the most well-known algorithm is LinUCB \cite{linucb2,linucb1}.
It estimates the expected reward of each arm as a linear function of the context.
Thus, during round $t$, it estimates the regression coefficient $\mathbf{w}_t\in\mathbb{R}^d$ to compute the expected reward of arm $a$ as $\mathbf{w}_t^\top\mathbf{x}_{t,a}$.
The power of LinUCB comes from a closed form expression for the confidence bound while allowing fast learning of the regression coefficients.

As with UCB, the linear version can be applied either globally (all users treated the same) or per user.
In this scenario the later option is actually viable as the contexts allow the bandit to learn from fewer interactions.
Still, collaborative effects can be leveraged to further improve this baseline.
In fact, all works mentioned for the semi-contextual scenario actually build on top of LinUCB instead of UCB with this scenario in mind.

\section{Neighborhood Bandit}
In this section, we present our neighborhood-based bandit.
For ease of exposition and to motivate the algorithm, we first cover the semi-contextual version (see Algorithm~\ref{alg1}) where only the current user is provided as context.
We then consider the contextual version (see Algorithm~\ref{alg2}) where each item is associated with a feature vector to enable faster learning.

When considering whether to recommend an item, different perspectives arise.
A greedy approach recommends the item with the highest observed click-through rate (CTR).
A bandit approach might also explore items with uncertain CTR estimates.
From a collaborative filtering standpoint, it is crucial to account for how similar the clicking users are to the current user.
For example, if an item has a global CTR of $15\%$ but a $25\%$ CTR among similar users, then the personalized estimate should reflect the latter.

Our method combines these ideas: it adjusts past observations by user similarity and applies an adapted UCB algorithm on the weighted interactions, balancing exploration with personalized exploitation.

\subsection{Semi-contextual Version}

\begin{algorithm}
    \caption{NUCB}\label{alg1}
    \begin{algorithmic}[1]
        \REQUIRE exploration parameter $\alpha \in \mathbb{R}_{\geq 0}$
        \REQUIRE user similarity measure $\textsc{sim}:\mathcal{U}\times\mathcal{U}\rightarrow[0,1]$
        \REQUIRE user similarity importance weight $\beta \in \mathbb{R}_{\geq 0}$
        \STATE $n_{u,a} \gets 0$ for all $u \in \mathcal{U}, a \in \mathcal{A}$
        \COMMENT{impression counts} \label{algl:init1}
        \STATE $c_{u,a} \gets 0$ for all $u \in \mathcal{U}, a \in \mathcal{A}$ \COMMENT{click counts} \label{algl:init2}
        \FOR{$t = 1, \dots, T$}
        \STATE receive user $u_t$ to serve
        \STATE get set of available arms $\mathcal{A}_t \subseteq \mathcal{A}$
        \FOR{$a\in\mathcal{A}_t$}
        \STATE compute aggregate counts $\hat{c}_{t,a}$ and $\hat{n}_{t,a}$ using \eqref{eq:agg_final1} and \eqref{eq:agg_final2}
        \ENDFOR
        \STATE compute normalization factor $z_t$ using \eqref{eq:norm} \label{algl:norm}
        \FOR{$a\in\mathcal{A}_t$}
        \STATE $p_{t,a} \gets \dfrac{z_t\hat{c}_{t,a}}{z_t\hat{n}_{t, a}} + \alpha \sqrt{\dfrac{\log t}{z_t \hat{n}_{t, a}}}$ \COMMENT{calculate item scores} \label{algl:scores}
        \ENDFOR
        \STATE select arm $a_t=\argmax_{a\in\mathcal{A}_t}p_{t,a}$ \label{algl:argmax}
        \STATE observe payoff $r_t$ for arm $a_t$
        \STATE $n_{u_t, a_t} \gets n_{u_t, a_t} + 1$ \label{algl:update1}
        \STATE $c_{u_t, a_t} \gets c_{u_t, a_t} + r_t$ \label{algl:update2}
        \ENDFOR
    \end{algorithmic}
\end{algorithm}

Our algorithm (dubbed \textsc{NUCB} for Neighborhood \textsc{UCB}) is based on running a separate instance of \textsc{UCB} per user.
As such, \textsc{NUCB} maintains a count of impressions (number of recommendation) and clicks for each user-item pair.
These counts are initialized to zero and increase each time a user clicks or views the recommendation of a given item (see lines~\ref{algl:init1}-\ref{algl:init2} and~\ref{algl:update1}-\ref{algl:update2}).

When a user $u_t$ arrives during round $t$, \textsc{NUCB} first computes aggregate click counts $\hat{c}_{t,a}$ and aggregate impression counts $\hat{n}_{t,a}$ for each available item $a\in\mathcal{A}_t$.
This aggregation is based on the total count of the item plus a weighted sum over the counts of all users, so that more similar users contribute more to the total:
\begin{equation} \label{eq:agg_final1}
    \hat{c}_{t,a} = \sum_{u^\prime\in\mathcal{U}}(1+\beta\textsc{sim}(u_t, u^\prime))c_{u^\prime,a}
\end{equation}
\begin{equation} \label{eq:agg_final2}
    \hat{n}_{t,a} = \sum_{u^\prime\in\mathcal{U}}(1 + \beta\textsc{sim}(u_t, u^\prime))n_{u^\prime,a}
\end{equation}
where $\textsc{sim}_\textsc{u}(u_t, u) \in [0,1]$ indicates the similarity between users $u_t$ and $u$, and $\beta_\textsc{u}$ is a hyper-parameter controlling the influence of user-based similarity on the total.

We include global information by adding 1 to the similarity to combat data scarcity.
When most similarities are zero (as is the case for new users) or when the counts of similar users are low (as is the case for new items), the aggregated count will mostly consist of global information.
This will make the algorithm act as if it were using a single instance of UCB.
As more information becomes available and the similar users start to have a significant number of interactions, the global information will no longer dominate and the algorithm will exhibit more personalization.
Our experiments in Section~\ref{sec:experiments} show the importance of this behavior.

Line~\ref{algl:norm} calculates a normalization factor to ensure that UCB does not underestimate the confidence bound.
Without normalization, the aggregate counts would make it seem as if the items were impressed more often than they actually are, leading to an over confident bound and reduced exploration.
Instead, the total number impression should remain unaffected and only the way they are distributed across items should change.
This is achieved by multiplying the click and impression counts by the factor
\begin{equation} \label{eq:norm}
    z_t = \frac{\sum_{u\in\mathcal{U}}\sum_{a\in\mathcal{A}_t}{n_{u,a}}}{\sum_{a\in\mathcal{A}_t}{\hat{n}_{t,a}}}
\end{equation}
Combined with aggregation, this normalization can be thought of as ``skewing'' the dataset of past interactions towards a dataset which contains the same number of observations, but where a greater proportion are with users that are similar to the current user.

The rest of the algorithm follows the typical formulation of UCB.
Line~\ref{algl:scores} computes the value of each item as the mean reward plus an estimate of the confidence bound (which depends on the number of impressions and elapsed rounds).
Line~\ref{algl:scores} also applies the normalization, which makes it clear that the CTR is unaffected and normalization is only for the benefit of the bandit algorithm and its estimate of uncertainty.
Finally, line~\ref{algl:argmax} selects the item with the highest value and recommends this to the user.

Because only the counts are affected by this method, our approach is not limited to UCB and can be easily applied to Thompson Sampling or other non-contextual bandit algorithm which base their decisions on impression and click counts.

\subsubsection{Extension to item-based similarity}
Collaborative effects also apply to items.
Given a similarity measure between items $\textsc{sim}_\textsc{a}:\mathcal{A}\times\mathcal{A}\rightarrow[0,1]$ and an importance weight $\beta_\textsc{A}\in\mathbb{R}_{\geq 0}$, the following term can be added to the aggregate click and impression counts (replacing $c_{u_t, a^\prime}$ with $n_{u_t, a^\prime}$ accordingly):
\begin{equation}
    \beta_\textsc{a}\sum_{a^\prime \in \mathcal{A}}{\textsc{sim}_\textsc{a}(a, a^\prime)c_{u_t, a^\prime}}
\end{equation}
This will add counts from the current user with similar items to the total.
If a user has interacted with many similar items this can be very informative.
The effect of this variant is investigated in Section~\ref{sec:experiments}.

\subsubsection{Similarity measures}
For brevity, the presented algorithm assumes the similarity measures are simply given.
In practice, they can be batch-learned online based on the interactions.
An effective way of doing so is by using pairwise cosine similarity based on the click matrix $\mathbf{C}\in\mathbb{R}^{|\mathcal{U}|\times|\mathcal{A}|}$ where each entry $c_{u,a}$ is simply the click count for the given user and item.
Using this approach, both the pairwise user and pairwise item similarities can be determined online.

To limit the number of similarities that need to be stored and decrease the computational cost, the aggregated counts can be computed using only the top-$k$ most similar users and items, similar to $k$-nearest neighbor approaches.

\subsection{Contextual Version}
\begin{algorithm}
    \caption{NLinUCB}\label{alg2}
    \begin{algorithmic}[1]
        \REQUIRE exploration parameter $\alpha \in \mathbb{R}_{\geq 0}$
        \REQUIRE user similarity measure $\textsc{sim}:\mathcal{U}\times\mathcal{U}\rightarrow[0,1]$
        \REQUIRE user similarity weight $\beta \in \mathbb{R}_{\geq 0}$
        \REQUIRE number of features $d \in \mathbb{N}$
        \STATE $\mathbf{M}_u \gets \mathbf{I}_d \in \mathbb{R}^{d \times d}$ for all $u\in\mathcal{U}$
        \STATE $\mathbf{b}_u \gets \mathbf{0} \in \mathbb{R}^d$ for all $u\in\mathcal{U}$
        \FOR{$t = 1, \dots, T$}
        \STATE receive user $u_t \in\mathcal{U}$ to serve
        \STATE get contexts $\mathbf{x}_1,\dots,\mathbf{x}_{k_t}\in \mathbb{R}^d$ describing the available arms
        \STATE $\mathbf{\hat{M}}_t \gets \mathbf{I}_d + \sum_{u\in\mathcal{U}}{(1+\beta\textsc{sim}(u_t,u)) (\mathbf{M}_u}-\mathbf{I}_d)$ \label{algl:agg1}
        \STATE $\mathbf{\hat{b}}_t \gets \sum_{u\in\mathcal{U}}{(1+\beta\textsc{sim}(u_t,u))\mathbf{b}_u}$ \label{algl:agg2}
        \STATE $\mathbf{\hat{w}}_t \gets \mathbf{\hat{M}}_t^{-1}\mathbf{\hat{b}}_t$
        \STATE $z_t \gets \dfrac{||\mathbf{I}_d + \sum_{u\in\mathcal{U}}(\mathbf{M}_u - \mathbf{I}_d)||}{||\mathbf{\hat{M}}_t||}$
        \FOR{$a = 1,\dots,k_t$}
        \STATE $p_{t,a} \gets \mathbf{\hat{w}}_t^\top\mathbf{x}_a + \alpha\sqrt{\mathbf{x}^\top_a(z_t\mathbf{\hat{M}}_t)^{-1}\mathbf{x}_a}$
        \ENDFOR
        \STATE select arm $a_t=\argmax_{a}p_{t,a}$
        \STATE observe payoff $r_t$ for arm $a_t$
        \STATE $\mathbf{M}_{u_t} \gets \mathbf{M}_{u_t} + \mathbf{x}_{a_t}\mathbf{x}_{a_t}^\top$
        \STATE $\mathbf{b}_{u_t} \gets \mathbf{b}_{u_t} + r_t\mathbf{x}_{a_t}$
        \ENDFOR
    \end{algorithmic}
\end{algorithm}

The contextual version of our algorithm operates in much the same way as the semi-contextual version, except LinUCB is adapted instead of UCB.
This means that there are no simple counters, but instead matrices $\mathbf{M}_u$ and vectors $\mathbf{b}_u$ which are incrementally updated and used to estimate the regression coefficients and confidence bound~\cite{linucb2}.
Similar to before, these matrices and vectors are aggregated based on global information and similarity with other users (see lines \ref{algl:agg1} and \ref{algl:agg2}).
This aggregation is similar to the clustering of bandit algorithms, except they don't use weighted sums and also don't include global information \cite{club,dynucb,cofiba,cab,sclub}.

As with the semi-contextual version, the user similarity can be learned online based on cosine similarity.
In this case, the underlying values used for this could be the $\mathbf{b}_u$ vectors as they serve a similar function to the click counts in the semi-contextual case.
Compared to the semi-contextual case, the item-based extension isn't really needed here since the contextual nature already provides a way in which interactions with one item inform decision for other items.

\section{Experiments} \label{sec:experiments}
\subsection{Evaluation Methodology}
We use the replay evaluation method \cite{replay}, which relies on a dataset of bandit feedback (i.e. containing both clicks and non-clicks) collected by recommending random items.
During evaluation, each dataset entry is either discarded or kept based on whether the actions of the algorithm being evaluated matches with what is recorded.
This approach provides an unbiased counterfactual view of how an algorithm would have performed if it had been used instead of the random recommendations.
The downsides of this evaluation procedure are the strict requirements on the dataset for this to work well.
The two public datasets that are most often used are two from Yahoo!, but unfortunately these datasets do not contain reliable user identifiers and have very few items.

Because of this limitation, we follow related work and also consider simulations based on traditional recommendation system datasets \cite{club,cab,dynucb}.
These datasets contain interactions between users and items.
Under the assumption that recorded interactions represent relevant items, reward can be determined for arbitrary user-item pairs simply by looking at the dataset.
The reward is 1 if the user interacted with the item and 0 otherwise.

Concretely, we operate on a fixed number of rounds.
The number of rounds is 200,000 for the semi-contextual scenario and 50,000 for the contextual scenario to match related works~\cite{club,cab} and because faster learning is possible through the contexts.
During each round, a user is chosen uniformly at random to be the current user.
The learner is presented with this user and a pool of available items.
The pool consists of 1 relevant and 24 non-relevant items that are chosen at random \cite{gangofbandits}.
If no relevant items remain for the current user, another user is chosen instead.
After the learner selects an item, the reward is determined from the dataset and the next round begins.
To make the simulation more realistic, we ensure that the item pool never contains items that were previously recommend to the current user.

\subsection{Datasets}
Statistics for the used datasets can be found in Table~\ref{tab:datasets}.

\begin{table}[t]
    \centering
    \caption{Dataset statistics after pre-processing. Showing number of users and items, context size (where applicable) and size of dataset.}
    \label{tab:datasets}
    \begin{tabular}{l|rrrr}
        Dataset     & $|\mathcal{U}|$ & $|\mathcal{A}|$ & $d$ & records   \\
        \hline
        Yahoo! news & 18,363          & 323             & N/A & 2,829,308 \\
        LastFM      & 1,892           & 17,632          & 25  & 92,834    \\
        Delicious   & 1,867           & 69,223          & 25  & 104,799   \\
    \end{tabular}
\end{table}

For our evaluations using the replay method, we use the Yahoo! ``Today Module'' news recommendation dataset\footnote{Yahoo! Webscope dataset ydata-frontpage-todaymodule-clicks-v2\_0}.
We adopted the same pre-processing used by related clustering of bandit papers and used the larger of the two versions they consider~\cite{club,cofiba}.
This pre-processing includes deriving user identities from the user features present in the dataset.
We should note that this results in unrealistic ``users'' with thousands of interactions per day.
Since this dataset contains no item features, this falls under the semi-contextual scenario.

For our simulations using traditional datasets we used LastFM and Delicious\footnote{
    Both LastFM and Delicious were made available by the HetRec 2011 workshop.
    They were extracted from the music streaming service Last.FM and social bookmarking website Delicious.
}~\cite{hetrec}.
We performed the same tag analysis as all clustering of bandit papers to create feature vectors~\cite{gangofbandits} for the items, which allows us to use these dataset for both contextual scenarios.
For the fully contextual scenario, we did not remove any users or items to align with previous experimental workflows.
For the semi-contextual scenario, we kept the 1000 most occurring items because otherwise none of the algorithms were able to learn much.

LastFM and Delicious represent opposites in the way rewards depend on users.
On LastFM, there are many popular artists liked by everyone, resulting in rewards that depend less on the user and more on the item.
Delicious is the opposite with no popular items and each item instead being liked by only a handful of users.
This makes personalization more important for Delicious.

\subsection{Algorithms}
We compare our algorithm (NUCB and NLinUCB) against the following baselines and state-of-the-art techniques:
\begin{itemize}
    \item \textsc{Random}: always selects a random item from the pool.
    \item \textsc{UCB}: the classical UCB algorithm.
    \item \textsc{CLUB}: an algorithm based on LinUCB which learns user clusters that share the same preferences. \cite{club}
    \item \textsc{DynUCB}: another clustering algorithm, but which uses k-means clustering and thus requires the number of clusters as a hyperparameter. \cite{dynucb}
    \item \textsc{SCLUB}: a recent extension of \textsc{CLUB} which allows for non-uniform distribution over users. \cite{sclub}
    \item \textsc{NBandit}: a recent multi-armed nearest-neighbor bandit algorithm which considers users as arms\footnote{We adapted the algorithm to only consider users which have clicked at least one item in the pool, otherwise the recommendations were random.} \cite{neighborbandit}.
\end{itemize}

For the semi-contextual case, the item features used by the contextual algorithms are simply one-hot encodings of the items.
For the contextual scenario we replace \textsc{UCB} with \textsc{ONE-LinUCB} and \textsc{MUL-LinUCB}, indicating the global and individual versions of LinUCB respectively.

\textsc{NBandit} was not used on the Yahoo! dataset because there are no reliable user identifiers.
Furthermore, as it cannot use item features, it was not evaluated in the contextual scenario.

For \textsc{NUCB} and \textsc{NLinUCB} we use online similarities based on the click matrix $C$ and the $\textbf{b}_u$ vectors as discussed previously.
The similarity weights $\beta$ and $\beta_\textsc{a}$ are both set to 100.
The effect of these choices is studied in Sections \ref{sec:global} and \ref{sec:useritem}.

For all experiments comparing the state of the art, the hyper-parameters were tuned using grid search on 20\% of the total number of round $T$, after which the optimal parameters were frozen.
This is similar to the parameter tuning procedure adopted by related works~\cite{club,cofiba,cab}.

\subsection{Comparison with the State of the Art}
\begin{figure}[h!]
    \centering
    {\includegraphics[width=0.6\linewidth]{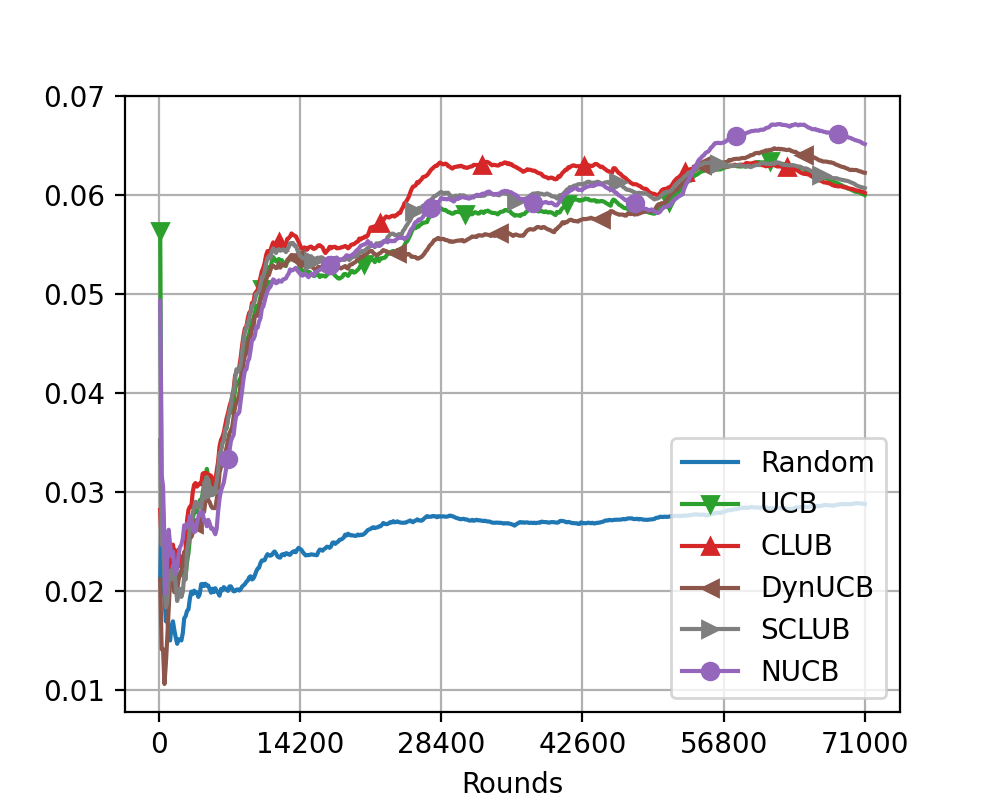}}
    \caption{Cumulative CTR of various algorithms on the Yahoo! dataset using the replay evaluation method.}
    \label{fig:exp1c}
\end{figure}

\begin{figure}[h!]
    \includegraphics[width=\linewidth]{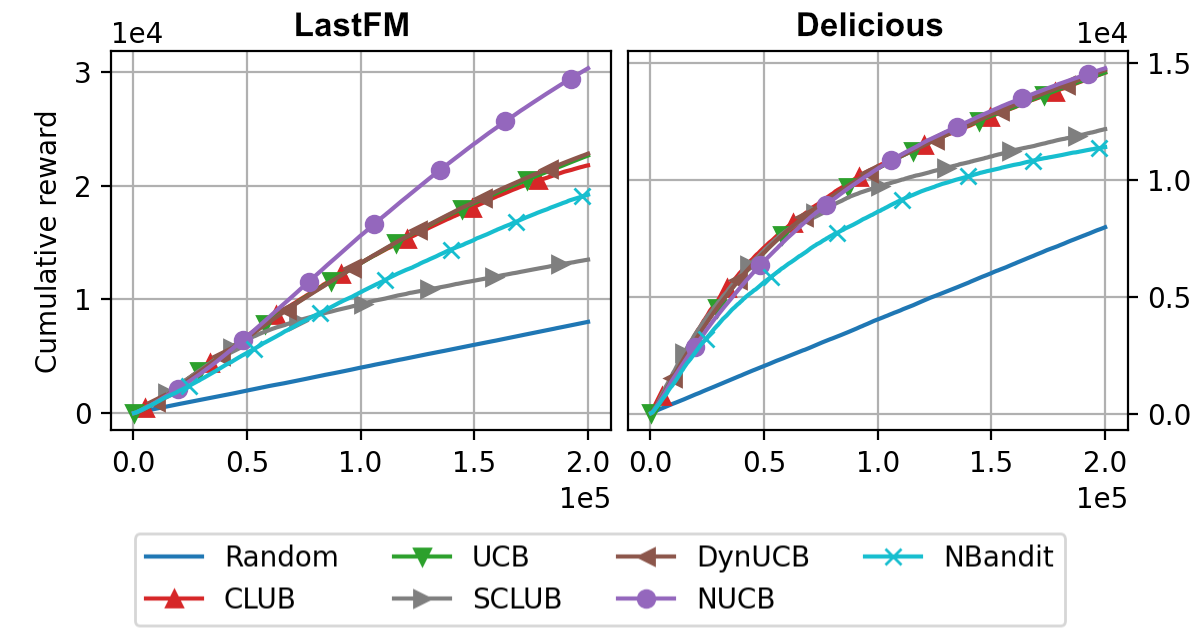}
    \caption{Cumulative reward of various algorithms for the semi-contextual scenario on LastFM and Delicious.}
    \label{fig:exp1a}
\end{figure}

Figure~\ref{fig:exp1c} shows the cumulative CTR (fraction of times the reward is 1 out of the number of retained records so far) of various algorithms on the Yahoo! dataset where we used the replay method.

\begin{figure}[t]
    \includegraphics[width=\linewidth]{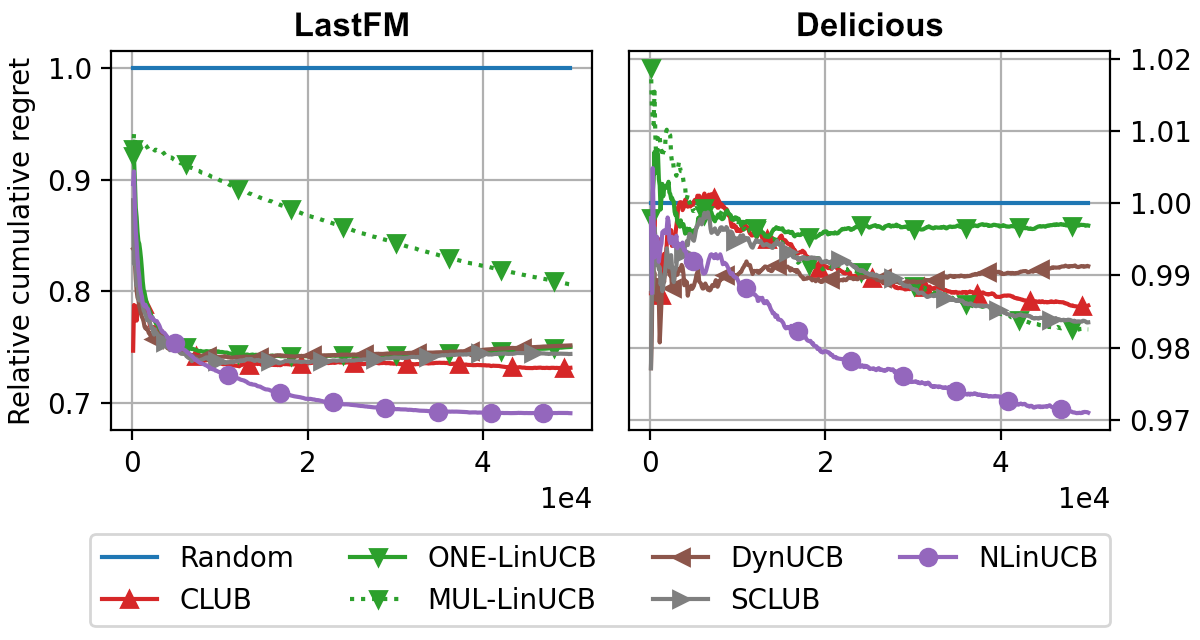}
    \caption{Cumulative relative regret and cumulative reward of various algorithms for the contextual scenario on LastFM and Delicious.}
    \label{fig:exp1b}
\end{figure}

Figure~\ref{fig:exp1a} shows the cumulative reward of various algorithms for the semi-contextual scenario on the LastFM and Delicious datasets.
Figure~\ref{fig:exp1b}  shows the cumulative regret relative to the regret of \textsc{Random}.
Regret measures the difference between the rewards obtained by the learner and the rewards obtainable if you know all rewards upfront.
We use regret to make comparisons against the experiments in related works easier.

\subsubsection{Semi-contextual scenario}
For the semi-contextual scenario, all algorithms struggle to outperform the \textsc{UCB} baseline.
On the Yahoo! dataset, \textsc{CLUB} and \textsc{NUCB} score better, but the improvement is minor and not consistent across the entire time horizon.
On LastFM only \textsc{NUCB} is able to improve over \textsc{UCB} and on Delicious no algorithms beat this baseline.

For all datasets, the optimal number of clusters for \textsc{DynUCB} is 1, which means it is essentially identical to \textsc{UCB}.
This also indicates that these datasets are not very suitable for clustering.
Furthermore, the optimal hyper-parameters for \textsc{CLUB} and \textsc{SCLUB} encourage both algorithms to keep the majority of users in a single cluster.
In fact, their performance starts to deteriorate once more users start to split off and form their own clusters.
Because of their design, both of these algorithms tend to form one big cluster and many small clusters containing few users.
In the semi-contextual scenario, such small clusters are problematic for the same reason why using a separate instance of UCB per user does not work: there are not enough interactions to learn from.

\subsubsection{Contextual scenario}
For the contextual scenario, our algorithm \textsc{NLinUCB} shows improvement over the baselines on both dataset.
This is somewhat unexpected, as previous results indicated that Delicious was not very suitable to collaborative filtering because every item is only liked by a few users \cite{cab}.

Our reproduced results are more or less consistent with related works \cite{club,cab}\footnote{
    On Delicious, the results we report are slightly worse while on LastFM all our results are slightly better.
    In both cases, the ranking of algorithms remains the same.
    We attribute this to differences with the tag analysis used to extract item features.
}
Because the rewards depend less on users for LastFM, it is no surprise that \textsc{ONE-LinUCB} performs better than \textsc{MUL-LinUCB} and the reverse is true for Delicious where personalization is more desired.
For delicious, all state-of-the-art clustering based algorithms fall between these two baselines while \textsc{NLinUCB} outperforms them.
This indicates that Delicious is more suitable to collaborative filtering than previously thought.
On LastFM, \textsc{CLUB} and \textsc{SCLUB} perform better than the \textsc{LinUCB} baselines, but not as much as \textsc{NLinUCB}.

We also observe that in this scenario, \textsc{CLUB} and \textsc{SCLUB} do not suffer when they settle on more clusters as they did for the semi-contextual scenario.
With the availability of item features, the aggregated information of a few users in a small cluster can be enough to make good predictions, which is not the case for the semi-contextual scenario.

\subsection{Global information} \label{sec:global}
\begin{figure}[t]
    \subfloat[semi-contextual]{\includegraphics[width=0.5\linewidth]{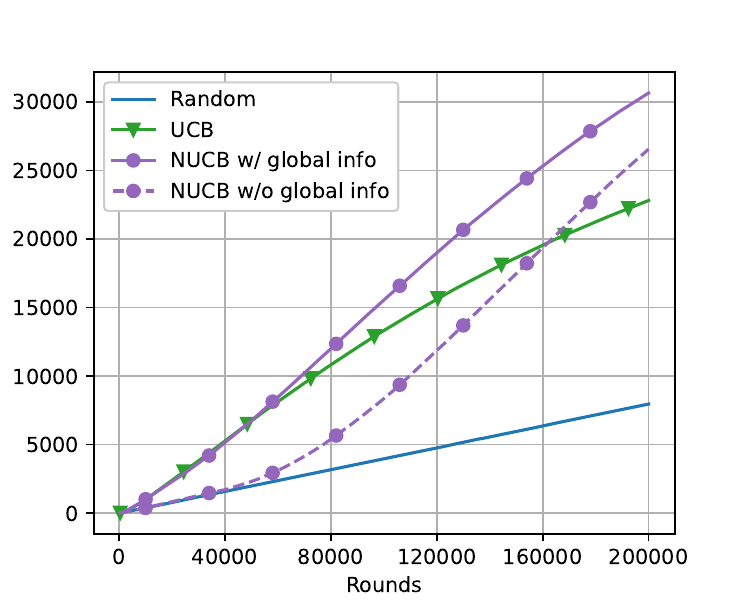}}
    \subfloat[contextual]{\includegraphics[width=0.5\linewidth]{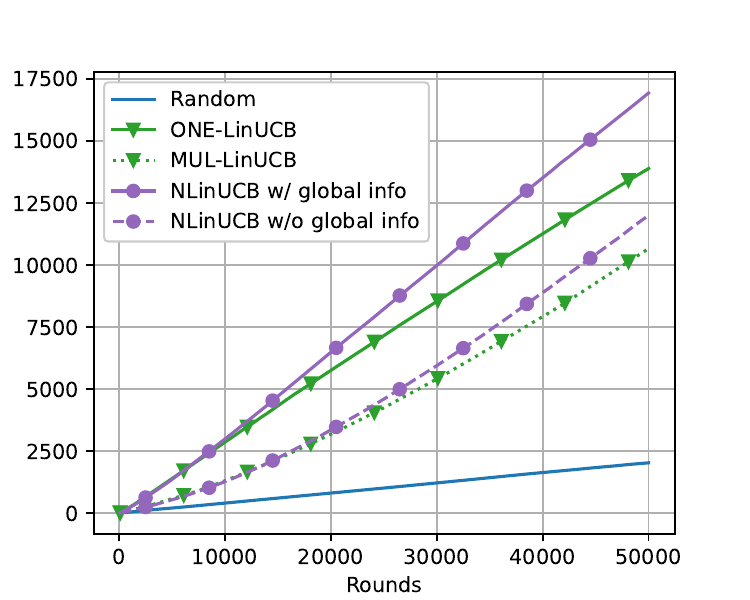}}
    \caption{Cumulative reward curves showcasing the effect of global information on lastFM.}
    \label{fig:exp2}
\end{figure}

In our adjusted click and impression count, we explicitly include global information when we add the weighted counts of similar users.
This global information turns our to be essential for good performance and the primary reason why our algorithm works well.
It allows the agent to keep up with \textsc{UCB} and \textsc{One-LinUCB} at the beginning when little similarity information is available, while still enabling personalization during later rounds.

Figure~\ref{fig:exp2} compares the cumulative reward of our algorithm when it does and does not use global information.
The results are for LastFM, but the conclusions equally apply to the other datasets.
As expected, the version with global information starts out on par with \textsc{UCB} and \textsc{One-LinUCB}, and rises above it as time goes on.
The variant without global information starts out more comparable with \textsc{Random} or \textsc{MUL-LinUCB}, but does catch up in later rounds.

It should also be noted that the cold start window where little similarity information is available, occurs per user.
Thus, in real world scenarios where there are a many new or anonymous users, the advantage of global information applies across all rounds, not only at startup.
The global information allows new users to benefit from the wealth of past interaction as if a single instance of \textsc{UCB} was used, while automatically transitioning to a more personalized algorithm as more information becomes available.
In this way it enables the best of both worlds.

\subsection{User- versus item-based aggregation}  \label{sec:useritem}
\begin{figure}[t]
    \centering
    {\includegraphics[width=0.5\linewidth]{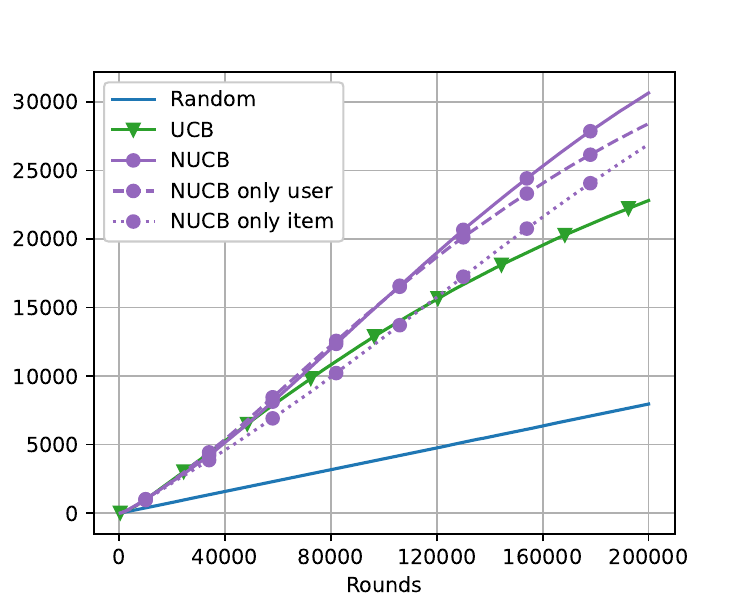}}
    \caption{Cumulative reward curves showcasing the effect of user- versus item-based aggregation for the semi-contextual scenario on LastFM.}
    \label{fig:exp4a}
\end{figure}

\begin{figure}[t]
    \subfloat[varying $\beta$]{\includegraphics[width=0.5\linewidth]{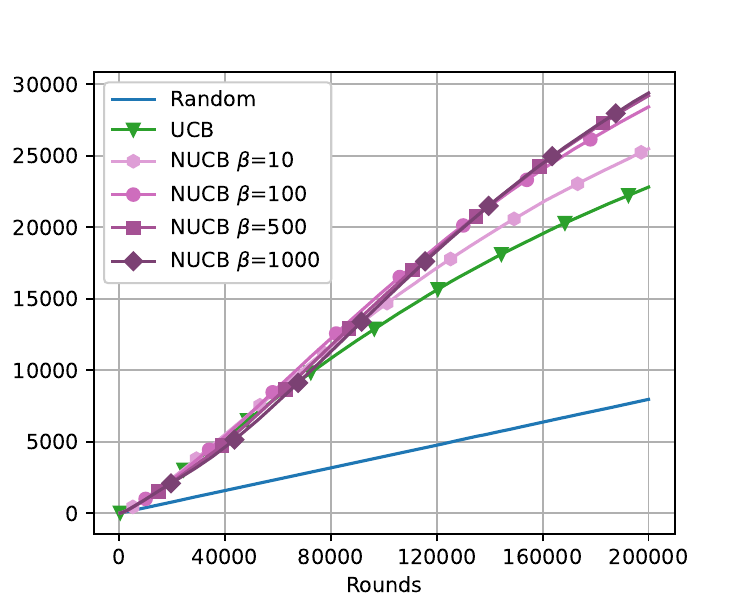}}
    \subfloat[varying $\beta_\textsc{a}$]{\includegraphics[width=0.5\linewidth]{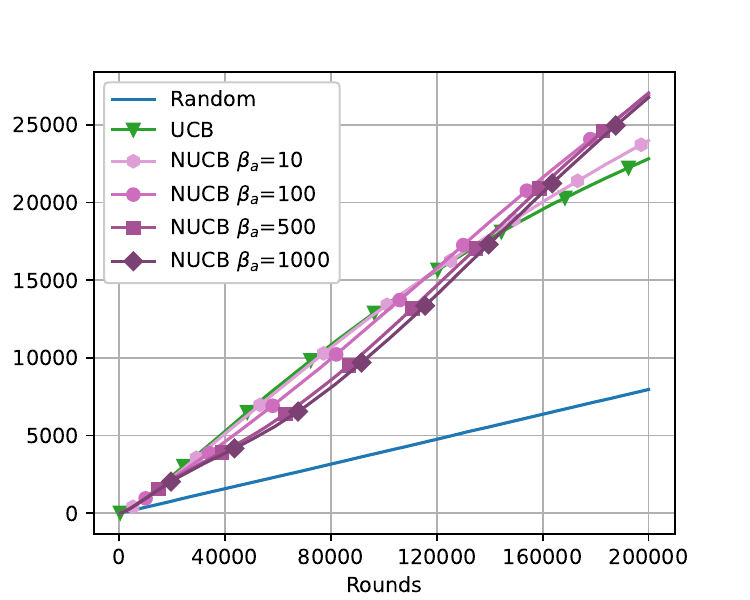}}
    \caption{Cumulative reward curves showcasing the effect of user and item similarity weights for the semi-contextual scenario on LastFM.}
    \label{fig:exp4b}
\end{figure}

Figure~\ref{fig:exp4a} compares aggregating based on user or item similarities on LastFM for the semi-contextual scenario.
User-based aggregation seems the most effective, but combining both yields the best results.

Figure~\ref{fig:exp4b} compares using different values for the similarity weights.
As can be seen, the value should be high, and too high generally is not detrimental.
The main function of this hyper-parameter is to ensure that the similarity information overpowers the global information after a certain number of iterations and as such the exact value does not matter.
This is good news, as it implies our proposed method does not have any hyper-parameters of concern besides the base exploration parameter $\alpha$ shared by all \textsc{UCB}-like algorithms.

\section{Related Work}
The most closely related works are a series of studies on online clustering of bandits \cite{club,dynucb,cofiba,cab,sclub}.
While our work does not rely on clustering, it follows the same general framework of basing predictions on aggregated user information.
Our work further makes the same assumptions about what information is available to the learner and that the goal is to achieve high cumulative reward.

Foundational to the work on clustering of bandits is the research on linear bandits \cite{linearbandits1,linearbandits2,linucb1}.
Among this work, LinUCB \cite{linucb2} is a well known approach.
In it's essence these algorithms assume that the rewards linearly depend on the context, which are typically feature vectors associated with users and/or items.

In another line of research, user relationships (e.g. from a social network) are used to speed up contextual bandit learning under the assumption that users share interests with their friends \cite{gangofbandits,colin}.
These works are related to ours in their collaborative nature, but different because we learn the user relations online instead of assuming them known apriori.
Therefore, they were not included in our comparison.

In another approach to collaborative bandits, the correlation between users and items is captured directly by learning latent features (e.g. through matrix factorization) \cite{factorUCB,hlinucb,PTS,ictrts,learningtointeract}.
These approaches work very differently from those discussed earlier and are mainly motivated by the case where no side information about users or items is available.
As our primary focus is on contextual bandits where we do have item features, we do not compare against these methods.

Distinct from other approaches in a recent neighbor-based algorithm which considers the users as the arms instead of the items \cite{neighborbandit}.
While it is also based on neighborhood collaborative filtering, it is fundamentally different because it does exploration of the users instead of the items.
It also cannot make use of item features.

\section{Conclusion and Future Work}
We have developed a novel neighborhood-based bandit algorithm that uses similarity weighting to personalize the predictions of a base bandit algorithm such as UCB or LinUCB.
We have demonstrated the effectiveness of our algorithm in a wide range of scenarios by considering multiple datasets and the availability of item features.
Importantly, our method incorporates global information to combat data scarcity.
This enables our approach to handle cold-start situations effectively, while still offering personalization as more information becomes available.
This is in contrast to state-of-the-art clustering bandit algorithms which simply aggregate cluster-level information.
When the clusters are small and contain few users, this can lead to poor performance, especially when there are no item features and the item pool is large.

An interesting avenue for future work is to integrate ideas from compression-based approaches such as KRIMP~\cite{krimp} to more efficiently model item histories.
Instead of relying on raw click matrices for similarity computation, a compressed representation of user-item interactions could be maintained.
This would allow faster and potentially more robust estimation of similarity-weighted click-through rates (CTR), particularly in large-scale settings.

\begin{credits}
    \subsubsection{\ackname} This work was funded by the FWO (Research Foundation — Flanders) [11A4D25N to N. Dani\"els].
\end{credits}

\bibliographystyle{splncs04}
\bibliography{main}

\end{document}